%% file: main.tex
\documentclass[conference]{IEEEtran}
\usepackage{xcolor}
\usepackage{graphicx}
\usepackage{array}
\usepackage{amssymb}
\usepackage{booktabs}
\usepackage{acronym}
\usepackage{tikz}
\usepackage[hidelinks]{hyperref}
\hypersetup{pdfauthor={Raul Taranco, Antonio Gonz\'alez},pdftitle={Characterizing the Memory Hierarchy of NVIDIA Ampere RT Cores}}
\input{tex/0_vars}

\input{tex/0_numbers}

\begin{document}
\bstctlcite{referenceStyle}

\title{Characterizing the Memory Hierarchy\\of NVIDIA Ampere RT Cores\vspace{-8pt}}
\author{\IEEEauthorblockN{\makebox[0.46\textwidth]{Raul Taranco}}
\IEEEauthorblockA{Huawei Technologies\\
Zurich, Switzerland\\
\href{mailto:raul.taranco@h-partners.com}{raul.taranco@h-partners.com}}
\and
\IEEEauthorblockN{\makebox[0.46\textwidth]{Antonio Gonz\'alez}}
\IEEEauthorblockA{Universitat Polit\`ecnica de Catalunya\\
Barcelona, Spain\\
\href{mailto:antonio@ac.upc.edu}{antonio@ac.upc.edu}}}
\IEEEoverridecommandlockouts
\IEEEaftertitletext{\vspace{-3\baselineskip}}
\maketitle
\thispagestyle{plain}
\pagestyle{plain}

\input{tex/0_abstract}
\acresetall

\input{tex/1_introduction}
\input{tex/2_background}
\input{tex/3_methodology}
\input{tex/4_traversal}
\input{tex/4_l0_cache}
\input{tex/5_l1_cache}
\input{tex/6_l2_dram}
\input{tex/7_sensitivity}
\input{tex/8_related_work}
\input{tex/9_conclusion}

\section*{Acknowledgment}
This work was supported by the ICREA Academia program and by grants PID2020-\allowbreak 113172RB-I00 and PID2024-\allowbreak 155476OB-I00,
funded by MCIU/AEI/\allowbreak 10.13039/\allowbreak 501100011033, FEDER/UE and ESF+.

\bibliographystyle{IEEEtran}
\bibliography{refs}

\end{document}

%% file: tex/0_vars.tex
\newcounter{observation}
\newcommand{\observation}[1]{\par\medskip\noindent\refstepcounter{observation}%
{\setlength{\fboxsep}{4pt}\fbox{\parbox{\dimexpr\linewidth-2\fboxsep-2\fboxrule\relax}{\textbf{Observation~\theobservation.} #1}}}\par\medskip}
\DeclareRobustCommand{\pathstep}[1]{\tikz[baseline=(n.base)]\node[circle, fill=black, text=white, inner sep=0pt,
  minimum size=2.8mm, font=\bfseries\fontsize{6}{6}\selectfont] (n) {#1};}
\newcommand{\stepStack}{\pathstep{1}}
\newcommand{\stepNode}{\pathstep{2}}
\newcommand{\stepLeaf}{\pathstep{3}}
\newcommand{\stepHome}{\pathstep{4}}
\newcommand{\stepFill}{\pathstep{5}}
\newcommand{\stepLtwo}{\pathstep{6}}
\newcommand{\stepDram}{\pathstep{7}}
\acrodef{BVH}{bounding volume hierarchy}
\acrodef{SM}{streaming multiprocessor}
\acrodef{TLAS}{top-level acceleration structure}
\acrodef{TPC}{texture processing cluster}
\acrodef{BLAS}{bottom-level acceleration structure}
\acrodef{RT}{ray-tracing}
\acrodef{LRU}{least recently used}
\acrodef{SLRU}{segmented LRU}
\acrodef{FIFO}{first-in first-out}
\acrodef{SRRIP}{static re-reference interval prediction}
\acrodef{NMRU}{not-most-recently-used}
\acrodefplural{BVH}[BVHs]{bounding volume hierarchies}

\acrodef{MAPE}{mean absolute percentage error}

%% file: tex/0_numbers.tex
\newcommand{\bvhChildSlots}{12}%

\newcommand{\lOneHitCycles}{110}%
\newcommand{\lOneMissCycles}{305}%

\newcommand{\ncWarmLost}{10}%
\newcommand{\ncWarmLossLines}{2}%
\newcommand{\ncExShort}{552}%
\newcommand{\ncExLong}{1064}%
\newcommand{\ncHeldAgainB}{12}%
\newcommand{\shareTpcLo}{0.35}%
\newcommand{\shareTpcHi}{0.54}%
\newcommand{\shareCrossLo}{0.87}%
\newcommand{\shareCrossHi}{1.26}%
\newcommand{\ncAddrBitLo}{12}%
\newcommand{\ncAddrBitHi}{19}%
\newcommand{\ncLaunchLost}{third}%
\newcommand{\homeBits}{7, 10, 11, 12, 16 and 21}%
\newcommand{\homeBitTop}{21}%
\newcommand{\homeCases}{232}%
\newcommand{\sceneHomeBits}{7, 10, 11, 12, 20, 21 and 26}%
\newcommand{\sceneHomeMissed}{10}%
\newcommand{\homeScenes}{13}%
\newcommand{\ncmRing}{16}%
\newcommand{\ncmStack}{four}%
\newcommand{\ncmFitConfigs}{21,105}%
\newcommand{\ncmFitSequences}{four}%
\newcommand{\ncmFitCounts}{113}%
\newcommand{\ncmFitRing}{100}%
\newcommand{\ncmFitUnified}{59}%
\newcommand{\ncmFitBlocks}{55}%
\newcommand{\ncmOnsetLoss}{17}%
\newcommand{\ncmLeafTestCells}{232}%
\newcommand{\ncmLeafTestExact}{228}%
\newcommand{\ncmLeafTestExactPzero}{226}%
\newcommand{\ncmReverseChanged}{64}%
\newcommand{\ncmReversePairs}{72}%
\newcommand{\ncmStackTestValues}{888}%
\newcommand{\ncmStackUnboundedExact}{296}%
\newcommand{\ncmStackTargets}{592}%
\newcommand{\ncmReplayUnbounded}{0}%
\newcommand{\ncmStackTestWalks}{41}%
\newcommand{\ncmNodeTestValues}{322}%
\newcommand{\ncmNodeTestSep}{116}%
\newcommand{\ncmNodeTestSepExact}{112}%
\newcommand{\ncmRootSepExact}{0}%
\newcommand{\ncmReplayThree}{152}%
\newcommand{\ncmReplayFive}{0}%
\newcommand{\ncmRecordsExact}{13797}%
\newcommand{\ncmRecords}{15230}%
\newcommand{\ncmExLeafLines}{eight}%
\newcommand{\ncmExBlocks}{seven}%
\newcommand{\ncmExLostA}{18}%
\newcommand{\ncmExLostB}{22}%
\newcommand{\ncmExSlots}{12}%
\newcommand{\ncmExNextBlock}{19}%
\newcommand{\ncmExPivot}{21}%
\newcommand{\ncmVariableGroups}{23}%
\newcommand{\ncmAllGroups}{24}%
\newcommand{\ncmVicTestSep}{134}%
\newcommand{\homeRepSumLo}{0.97}%
\newcommand{\homeRepSumHi}{1.03}%

\newcommand{\lOneWays}{4}%
\newcommand{\lOneSets}{256}%
\newcommand{\lOneIdxBitLo}{7}%
\newcommand{\lOneIdxBitHi}{20}%
\newcommand{\lOneProtMax}{2}%
\newcommand{\lOneRgHeld}{704}%
\newcommand{\lOneRgLost}{708}%
\newcommand{\lOneRgKB}{88}%
\newcommand{\lOneNoneHeld}{968}%
\newcommand{\victimStep}{0x9d}%

\newcommand{\wtLocalSectors}{3}%
\newcommand{\ltwoMB}{4}%
\newcommand{\dirtyKneeMB}{2}%
\newcommand{\cleanEdgeMB}{3.5}%
\newcommand{\simZeroHiMB}{3}%
\newcommand{\fAtThreePct}{66}%

\newcommand{\scenesPaired}{51}%
\newcommand{\abTagSets}{256}%
\newcommand{\abFrames}{512}%
\newcommand{\abHalfSets}{128}%
\newcommand{\abLruSectors}{40}%
\newcommand{\rtsScenes}{56}%
\newcommand{\rtsShareMed}{25}%
\newcommand{\rtsBoundN}{two}%
\newcommand{\rtsMinSectors}{370}%
\newcommand{\rtsMinRays}{171,168}%
\newcommand{\rtsMinWarps}{5,349}%
\newcommand{\rtsBaseMed}{0.91}%
\newcommand{\rtsNoMed}{1.69}%
\newcommand{\rtsNoFarther}{52}%
\newcommand{\abStackRtLookups}{$-$4.9}%
\newcommand{\abStackAllLookups}{$-$1.1}%
\newcommand{\abStackAllSectors}{$-$0.2}%
\newcommand{\abNoLzReads}{+0.1}%
\newcommand{\abNoLzRtLookups}{+62.0}%
\newcommand{\abNoLzAllLookups}{+13.0}%
\newcommand{\abNoLzAllSectors}{+0.1}%
\newcommand{\abNoLzLookWith}{4.5}%
\newcommand{\abNoLzLookWithout}{16.7}%
\newcommand{\abNoLzLookFar}{49}%
\newcommand{\abStackMed}{$-$6.5}%
\newcommand{\abStackMedMag}{6.5}%
\newcommand{\abStackLookWithout}{5.0}%
\newcommand{\abOwnMedMag}{16.4}%
\newcommand{\abOwnSectFar}{42}%
\newcommand{\abSecMedMag}{30.6}%
\newcommand{\abFtagSectWith}{15.2}%
\newcommand{\abFtagSectWithout}{22.3}%
\newcommand{\abCapSectWith}{6.4}%
\newcommand{\abCapSectErrWith}{+4.3}%
\newcommand{\abCapSectErrWithout}{$-$4.1}%
\newcommand{\tNcCardA}{8}%
\newcommand{\tNcBaseA}{8}%
\newcommand{\tNcVsA}{178}%
\newcommand{\tNcCardB}{0}%
\newcommand{\ncBaseHeldLoop}{0}%
\newcommand{\tNcVsB}{230}%
\newcommand{\tNcLadderCells}{19}%
\newcommand{\tNcLadderExact}{10}%
\newcommand{\tNcLadderShort}{8}%
\newcommand{\tNcLadderShortBy}{2}%
\newcommand{\tNcInstanceSectors}{2}%
\newcommand{\tNcInstanceBytes}{64}%
\newcommand{\tNcLadderOffLines}{11}%
\newcommand{\tNcLadderOffBase}{36}%
\newcommand{\tNcLadderOffCard}{0}%
\newcommand{\tNcLadderOffVs}{198}%
\newcommand{\tNcLadderOffAs}{36}%
\newcommand{\tFillCardA}{0}%
\newcommand{\tFillBaseA}{0}%
\newcommand{\tFillVsA}{256}%
\newcommand{\tFillAsA}{0}%
\newcommand{\tFillCardB}{1}%
\newcommand{\tFillBaseB}{5}%
\newcommand{\tFillVsB}{256}%
\newcommand{\tFillAsB}{0}%
\newcommand{\tChaseCard}{0.49}%
\newcommand{\tChaseBase}{0.47}%
\newcommand{\tChaseVs}{0.00}%
\newcommand{\tChaseAs}{1.00}%
\newcommand{\dsNoNcAt}{82}%
\newcommand{\ncWarmLostSectors}{40}%
\newcommand{\relVsLookAbs}{34.4}%
\newcommand{\relAsSectAbs}{7.5}%

%% file: tex/0_abstract.tex
\begin{abstract}
Modern GPUs trace rays with dedicated \ac{RT} units that traverse a bounding-volume hierarchy through chains of dependent memory reads. Although prior studies have used compute kernels to characterize NVIDIA GPU caches, the detailed memory path of the \ac{RT} units is not publicly documented. We characterize a ray's memory path from the \ac{RT} unit to DRAM using controlled microbenchmarks on an NVIDIA GeForce RTX 3070 Ti Laptop GPU (Ampere). Reads from the \ac{RT} units follow a different path to the L2 than compute loads. They appear to pass through an L0 consisting of separate node and leaf caches shared by the two \acp{SM} of a texture processing cluster. L0 misses map by address to either \ac{SM}'s private L1, which fetches whole lines and inserts them unprotected like compute data. Beyond the L1, the \ltwoMB{}~MB L2 writes dirty lines back to DRAM once modified data reaches half its capacity (\dirtyKneeMB{}~MB). We then implement this cache model in an existing ray-tracing GPU simulator and validate it against hardware counters on full scenes. Modeling the L0 cache cuts mean L1-lookup error from \abNoLzLookWithout{}\% to \abNoLzLookWith{}\% and brings simulated \ac{RT} traffic very close to the real GPU.
\end{abstract}

%% file: tex/1_introduction.tex
\section{Introduction}\label{sec:intro}

Ray tracing produces realistic images by simulating how light propagates through a scene. Starting from the camera, a renderer traces rays to determine which surfaces are visible. From these surfaces, it traces additional rays to compute shadows, reflections, and indirect illumination.

Renderers typically represent scene geometry as a collection of triangles. Testing every ray for intersection with every triangle would be prohibitively expensive. To accelerate this search, the GPU driver groups nearby triangles in a tree of bounding boxes called a \ac{BVH}. If a ray misses a bounding box, the search can skip all the triangles inside that box.

On NVIDIA's Ampere RTX GPUs, each \ac{SM} contains a dedicated \ac{RT} unit for \ac{BVH} tree traversal and ray-triangle intersection tests~\cite{nvidiaGA102wp}. To choose which branches to follow, the \ac{RT} unit must first read the current node and test the ray against its child bounding boxes. Traversal thus requires a series of dependent reads. To predict memory traffic for a single ray, we need to know which reads reach each level of the cache hierarchy.

\begin{figure}[t]
\centering
\includegraphics[width=\columnwidth]{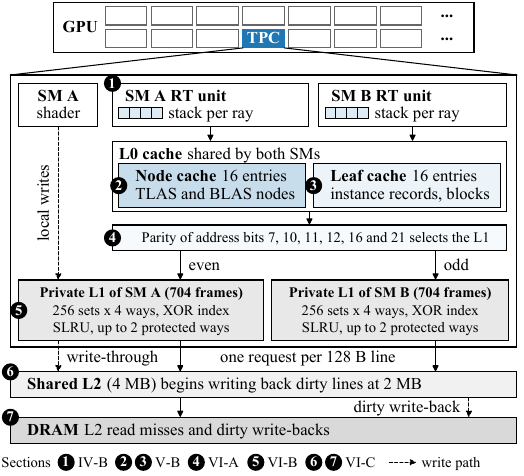}
\caption{Memory hierarchy for ray tracing. Each tile is a \acl{TPC} (\acs{TPC}). Its two \acs{RT} units share an L0. On a miss, the address selects one of two private L1 caches.}
\label{fig:path}
\end{figure}

Researchers have studied NVIDIA GPU caches with compute kernels that issue loads in a known order~\cite{wongDemystifying2010,meiDissecting2017,jiaDissectingVolta2018,wang2026uncoveringmemoryhierarchymodern,zhangInvalidateCompare2024}. In ray tracing, programmers specify the scene and the rays, but the \ac{RT} unit determines the traversal order.

GPU simulators differ in how they model L1 traffic. Vulkan-Sim~\cite{saedVulkanSim2022}, used in several studies of \ac{RT} units~\cite{liuLumiBench2023,chouTreelet2023,pan2026raybyrayfinegrainedresourcemanagement}, sends every \ac{RT} read to the issuing \ac{SM}'s L1 in its RTX 2060 memory configuration~\cite{vulkansimRTX2060cfg}. Taranco and Gonz{\'a}lez~\cite{taranco2026raytracinggpusimulatorcalibrated} reported a shared L0 cache ahead of the L1. They could not identify its replacement rule, so they modeled the L0 as a single \ac{LRU} cache.

Characterizing the L0 requires knowing when the \ac{RT} unit rereads a node. When a ray intersects several child bounding boxes, the \ac{RT} unit follows one branch and saves the others on a traversal stack. If some branches do not fit, the \ac{RT} unit may reread the node to recover them. Even if the L0 serves this read, the hit can affect which line the L0 evicts next.

In this paper, we characterize the memory hierarchy of the \ac{RT} units on an NVIDIA Ampere GPU. We confirm that the two \acp{SM} within a \ac{TPC} share an L0 cache (Fig.~\ref{fig:path}).

To study the traversal stack and the L0 together, we designed microbenchmarks for which competing models predict different L1 traffic. Our measurements support a \ncmStack{}-entry stack per ray~\stepStack{}.

Our measurements suggest that reading triangle data cannot evict a node needed for backtracking. We model the L0 as a node cache~\stepNode{} for internal nodes and a leaf cache~\stepLeaf{} for triangle blocks and records describing copies of a mesh. Each cache is fully associative, holds \ncmRing{} cache lines, and follows a variant of the \ac{NMRU} replacement policy described in Section~\ref{sec:ncmachine}.

Each L0 miss~\stepHome{} goes to the line's home L1, one of two per \ac{TPC}. We varied the base address of the \ac{BVH} to identify the address bits that select the home L1. We then checked whether the predicted misses explained how traffic split between the two L1s. On an L1 miss, the home L1~\stepFill{} fetches a whole line from the L2~\stepLtwo{}, which writes modified lines back to DRAM~\stepDram{}.

We implemented our models in an existing ray-tracing GPU simulator and evaluated them against GPU measurements. Across \scenesPaired{} scenes, adding the L0 reduced the mean absolute percentage error in L1 lookups per ray from \abNoLzLookWithout{}\% to \abNoLzLookWith{}\%.

This paper makes four contributions.
\begin{itemize}
\item We characterize the node and leaf caches shared by both \acp{SM} in a \ac{TPC} and model their replacement policy (Section~\ref{sec:l0}).
\item We identify the address bits that map each L0 miss to its home L1 (Section~\ref{sec:home}).
\item We measure how the L1 inserts traversal lines, the usable L1 capacity during ray tracing, and when the L2 begins writing dirty lines back (Sections~\ref{sec:l1} and~\ref{sec:l2}).
\item We compare simulated and measured L1 and L2 traffic in full scenes and examine how each modeling choice affects accuracy (Section~\ref{sec:sensitivity}).
\end{itemize}

We will release the microbenchmarks and GPU measurements upon publication.

%% file: tex/2_background.tex
\section{Background}\label{sec:background}

\subsection{Bounding Volume Hierarchies}\label{sec:bg-rt}

To trace a ray, a GPU program called the ray-generation shader supplies the \ac{RT} unit with the scene's \ac{BVH} and the ray's origin, direction, and search range.

In our scenes the GPU driver builds a two-level \ac{BVH} so that copies of an object can share its geometry. The \ac{BLAS} groups the triangles of one object. The \ac{TLAS} groups the copies, or \emph{instances}, by position.

Traversal starts at the root of the \ac{TLAS}. At each internal node, the \ac{RT} unit tests the ray against the child bounding boxes. At a \ac{TLAS} leaf, it reads the instance record to locate the corresponding \ac{BLAS}. At a \ac{BLAS} leaf, it tests the ray against the triangles.

When a ray intersects several child bounding boxes, a depth-first traversal explores one branch before returning to the others. With a \emph{nearest-first} policy, the \ac{RT} unit explores these branches in the order in which the ray enters their boxes.

A full traversal stack holds references to all pending branches. The storage required grows with the number of rays in flight. Stackless algorithms save space by tracking progress at each level and revisiting the tree~\cite{laine2010restart}.

A short stack retains only a few references per ray~\cite{laine2019shortstack}. Once the stack empties, the \ac{RT} unit can recover branches that did not fit by \emph{restarting} at an ancestor and repeating the box tests~\cite{horn2007kdtree}. For wide \acp{BVH}, Vaidyanathan et al.~\cite{vaidyanathanWide2019} showed that a short stack substantially reduces storage with only a small increase in traversal steps.

\subsection{Footprint, Reads, and Traffic}\label{sec:bg-gpu}

To resume traversal, the \ac{RT} unit follows a reference from the stack and reads the corresponding node or triangle data. The shared L0 in each \ac{TPC} can serve these reads.

The \emph{memory footprint} comprises the distinct \ac{BVH} cache lines needed to trace one ray. \emph{Node lines} hold internal nodes of either tree, while \emph{leaf lines} hold instance records or triangle blocks. A traversal restart can increase the number of reads without increasing the memory footprint.

A read that misses in the L0 reaches one of the two private L1 caches in the \ac{TPC}. Each \ac{SM}'s L1 shares a 128~KB array with the shared memory allocated to a kernel~\cite{nvidiaGA102wp}. All \acp{TPC} share a \ltwoMB{}~MB L2 backed by DRAM.

On the GPU under study in this paper, each 128-byte L1 line has four 32-byte \emph{sectors}. The counters record one lookup per requested sector, even on an L1 hit.

%% file: tex/3_methodology.tex
\section{Methodology}\label{sec:method}

To characterize the L0, we need to know the order in which the \ac{RT} unit reads \ac{BVH} data. The GPU's performance counters report the number of L1 sector lookups, but they do not identify individual reads or their order.

We therefore modeled traversal and caching together. Following an approach used to study branch predictors~\cite{yavarzadehHalfHalf2023}, we selected rays for which competing models predicted different L1 traffic. We held the L0 model fixed when comparing stack capacities. For each replacement policy, we replayed the same sequence of \ac{BVH} reads. We retained the models that best fit the GPU measurements across experiments.

\subsection{Microbenchmark Design}\label{sec:method-probes}

\begin{figure}[!b]
\centering
\includegraphics[width=\columnwidth]{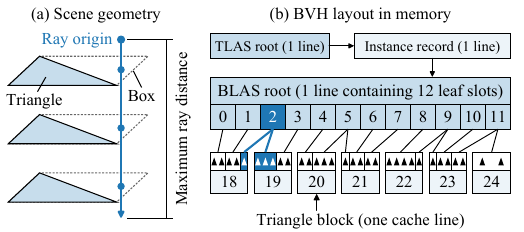}
\caption{(a) Three of the 32 planes. (b) The numbers below the triangles are cache line indices within the \ac{BLAS}. Blue highlights leaf slot 2 and its four triangles.}
\label{fig:probe}
\end{figure}

Fig.~\ref{fig:probe}a illustrates one of our microbenchmarks for studying traversal order at a fixed footprint. We placed one triangle on each of 32 parallel planes in a single mesh instance. We aimed a ray through every bounding box without hitting any triangle. Reversing the ray changes the order in which it enters the leaf boxes without changing the set of triangles tested.

We varied the number of planes to change the tree size and the placement of instances to change the traversal path. Reducing the \emph{maximum ray distance} restricted the search to a subset of the planes without changing the tree. In the cache sharing experiments, we varied the number of active threads and their placement across \acp{SM}.

The GPU driver groups triangles into leaves and stores them in an implementation-specific format. We decoded the \acp{BVH} to identify the cache lines needed for traversal. Each \ac{BLAS} node appears to occupy one cache line with up to \bvhChildSlots{} child slots. Each leaf slot gives the bounding box of a group of triangles and the location of that group in memory.

For the 32-plane mesh, the GPU driver grouped the triangles into \ncmExSlots{} leaves and packed them into \ncmExBlocks{} blocks of one cache line each. We checked the leaf offsets against the decoded triangle identifiers and the plane positions.

A leaf can span two blocks. Slot 2, for example, identifies the last triangle in block \ncmExLostA{} and the first three in block \ncmExNextBlock{}.

Traversal in either direction requires all \ncmExBlocks{} triangle blocks. The \ac{TLAS} root, the instance record, and the \ac{BLAS} root each occupy one cache line. The memory footprint of this ray is thus \ncWarmLost{} cache lines.

\subsection{Measuring Memory Traffic}\label{sec:counting}\label{sec:platform}

We ran our Vulkan microbenchmarks on an NVIDIA GeForce RTX 3070 Ti Laptop GPU (GA104) with locked clock frequencies. The L1 counters include traffic from both shaders and \ac{RT} units. We therefore summed sector lookups across \acp{SM} and subtracted those due to shader loads, stores, and texture reads.

In each launch, one thread repeatedly traced the ray in Fig.~\ref{fig:probe} to measure reuse. We varied the number of repetitions per launch while keeping the ray, the \ac{BVH}, and its address fixed. Each counter replay counted as a launch.

For launches with the same initial cache state, the difference in L1 lookups reflects the additional traversals. Let $S_n$ denote L1 sector lookups for one traversal and $n$ repetitions. Then $(S_m-S_n)/(m-n)$ gives the average increase per repetition. Each whole line fetched from the L1 adds four lookups.

Tables~\ref{tab:traversal} and~\ref{tab:l0org} report how often each model predicted the exact number of L1 sector lookups per launch.

%% file: tex/4_traversal.tex
\section{BVH Traversal}\label{sec:traversal}

During \ac{BVH} traversal, the sequence of L0 accesses depends on how the \ac{RT} unit chooses which branch to follow next and how it recovers pending branches when backtracking.

\subsection{Traversal Order}\label{sec:stack}

The \ac{RT} unit could process children in the order in which their references appear in the parent node. In this case, reversing the ray in Fig.~\ref{fig:probe} should leave L1 traffic unchanged. With nearest-first traversal, however, reversing the ray changes the order of memory accesses and may affect L0 reuse.

We compared opposite ray directions for the same mesh, cache history, and buffer placement. L1 traffic differed in \ncmReverseChanged{} of \ncmReversePairs{} comparisons. All other comparisons involved a single mesh with no reuse of triangle blocks between traversals.

The results support nearest-first traversal. We assume depth-first traversal and break ties by slot number.

\subsection{Traversal Stack Capacity}\label{sec:modeltests}

A smaller stack can require more node reads during backtracking. Even when the L0 serves these reads, they can change which lines it evicts next. L1 traffic can thus reveal differences in stack capacity.

\begin{table}[t]
\caption{\acs{BVH} traversal model accuracy}
\label{tab:traversal}
\centering\footnotesize
\begin{tabular*}{\columnwidth}{@{\extracolsep{\fill}}lr@{}}
\toprule
\textbf{Model} & \textbf{Exact matches} \\
\midrule
\multicolumn{2}{@{}l}{\textit{Traversal stack capacity}} \\
\quad Unbounded & \ncmReplayUnbounded/\ncmStackTargets \\
\quad Three entries & \ncmReplayThree/\ncmStackTargets \\
\quad Five entries & \ncmReplayFive/\ncmStackTargets \\
\quad Four entries~$\checkmark$ & \textbf{\ncmStackTargets/\ncmStackTargets} \\
\addlinespace
\multicolumn{2}{@{}l}{\textit{Traversal restart point}} \\
\quad \acs{BLAS} root & \ncmRootSepExact/\ncmNodeTestSep \\
\quad Deepest unfinished ancestor~$\checkmark$ & \textbf{\ncmNodeTestSepExact/\ncmNodeTestSep} \\
\bottomrule
\end{tabular*}
\par\smallskip
\noindent\parbox{\columnwidth}{$\checkmark$ Selected model.}
\end{table}

Our model places the nearest child on top of the stack and discards entries from the bottom on overflow. Each entry identifies a child node, a \ac{BLAS} leaf slot, or a group of consecutive instances.

Before taking measurements, we predicted L1 traffic for an unbounded stack and a \ncmStack{}-entry stack using the same L0 model (Section~\ref{sec:l0}). We varied instance layout, repetition count, and \ac{BVH} base address across \ncmStackTestWalks{} traversal paths.

Both models matched all \ncmStackUnboundedExact{} measurements from the first two launches of each experiment. The unbounded stack underestimated traffic in the remaining \ncmStackTargets{} cases. We replayed these cases with three and five entries, keeping the restart and replacement rules fixed (Table~\ref{tab:traversal}). Only the \ncmStack{}-entry stack matched all \ncmStackTestValues{} measurements.

\subsection{Traversal Restarts}\label{sec:restart}

During \ac{BVH} traversal, a short stack may discard references to branches of the tree that the \ac{RT} unit still needs to explore. Once the stack empties, the \ac{RT} unit must revisit a node to recover these branches. We call this a \emph{traversal restart}.

A simple approach is to restart traversal at the \ac{BLAS} root. Alternatively, the \ac{RT} unit can skip part of the tree by restarting at the nearest ancestor that still has unexplored branches.

In the microbenchmark of Fig.~\ref{fig:probe}, all \ncmExSlots{} leaves have the \ac{BLAS} root as their parent. Both approaches therefore require rereading the same node.

We used deeper trees to distinguish the two approaches. We varied the maximum ray distance and predicted L1 traffic for both restart points before taking measurements.

The two models predicted different L1 traffic in \ncmNodeTestSep{} of the \ncmNodeTestValues{} cases we analyzed (Table~\ref{tab:traversal}). In \ncmNodeTestSepExact{} of these cases, the measured traffic agreed with the prediction for the deepest unfinished ancestor. In the other cases, neither model reproduced the measurements.

\observation{\label{obs:traversal}Our measurements support nearest-first \ac{BVH} traversal with a \ncmStack{}-entry stack per ray. If the stack empties before traversal ends, our model restarts at the nearest ancestor with unexplored branches.}

%% file: tex/4_l0_cache.tex
\section{L0 Cache}\label{sec:l0}

\subsection{Evidence of L0 Reuse}\label{sec:reuse}

On each restart in Fig.~\ref{fig:probe}, the \ac{RT} unit can reuse the \ac{BLAS} root if the L0 still holds it. We traced the same ray repeatedly on a fresh Vulkan logical device (Section~\ref{sec:counting}).

\begin{figure}[t]
\centering
\includegraphics[width=\columnwidth]{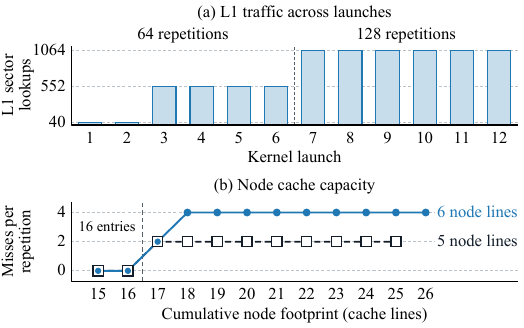}
\caption{(a) L1 lookups for the ray in Fig.~\ref{fig:probe}. (b) Estimated node misses.}
\label{fig:reuse}
\end{figure}

Each of the first two launches required just \ncWarmLostSectors{} L1 sector lookups (Fig.~\ref{fig:reuse}a), enough to fetch the \ncWarmLost{} cache lines once. Repeating the traversal added no lookups. Since even L1 hits count as lookups, the \ac{RT} unit reused the data ahead of the L1, consistent with the L0 reported by Taranco and Gonz{\'a}lez~\cite{taranco2026raytracinggpusimulatorcalibrated}.

From the \ncLaunchLost{} launch onward, each repetition added $(\ncExLong-\ncExShort)/(128-64)=\tNcCardA$ L1 sector lookups, equivalent to \ncWarmLossLines{} cache line fetches. The ray and its footprint were unchanged.

\subsection{Capacity and Organization}\label{sec:ncsize}

In a unified L0, triangle blocks can evict a node needed for backtracking. Separate caches prevent this, but either cache could hold instance records.

We varied the number of rays per launch for \ncmFitSequences{} ray sequences and compared \ncmFitCounts{} L1 measurements with predictions from \ncmFitConfigs{} cache configurations. Table~\ref{tab:l0org} reports the best fit for each organization.

\begin{table}[!ht]
\caption{L1 traffic predictions by L0 organization}
\label{tab:l0org}
\centering\footnotesize
\begin{tabular*}{\columnwidth}{@{\extracolsep{\fill}}lr@{}}
\toprule
\textbf{L0 organization} & \textbf{Exact matches} \\
\midrule
Unified cache & \ncmFitUnified/\ncmFitCounts \\
Separate caches, instance records with nodes & \ncmFitBlocks/\ncmFitCounts \\
Separate caches, instance records with triangles~$\checkmark$ & \textbf{\ncmFitRing/\ncmFitCounts} \\
\bottomrule
\end{tabular*}
\par\smallskip
\noindent\parbox{\columnwidth}{$\checkmark$ Selected model.}
\end{table}

The best fit placed instance records and triangle blocks in a \ncmRing{}-entry leaf cache. The model retained every node in these experiments, leaving the node cache capacity unresolved.

Fig.~\ref{fig:reuse}a showed that earlier launches affect reuse. To estimate node cache capacity, we varied their node and leaf footprints independently, then traced one of two rays requiring five or six node lines. Each launch fetched its nodes anew, so we summed the node footprints up to and including the test launch.

To estimate recurring node misses, we subtracted predicted leaf traffic and one fetch per node from L1 traffic and compared the remainder at one and 64 repetitions (Section~\ref{sec:counting}).

For both rays, node misses began to recur at a cumulative footprint of \ncmOnsetLoss{} node lines, regardless of the leaf footprint (Fig.~\ref{fig:reuse}b). We saw the same threshold on two other \acp{TPC}. These results support a separate \ncmRing{}-entry node cache.

We also tested whether one kernel could use all \ncmRing{} node entries. In all \ncmVicTestSep{} cases where restricting access changed the prediction, the measurements supported full access.

Varying \ac{BVH} base address bits \ncAddrBitLo{} through \ncAddrBitHi{} changed the miss count by at most one in all but one microbenchmark. This weak dependence on placement supports modeling both caches as fully associative.

\begin{figure}[!b]
\centering
\includegraphics[width=\columnwidth]{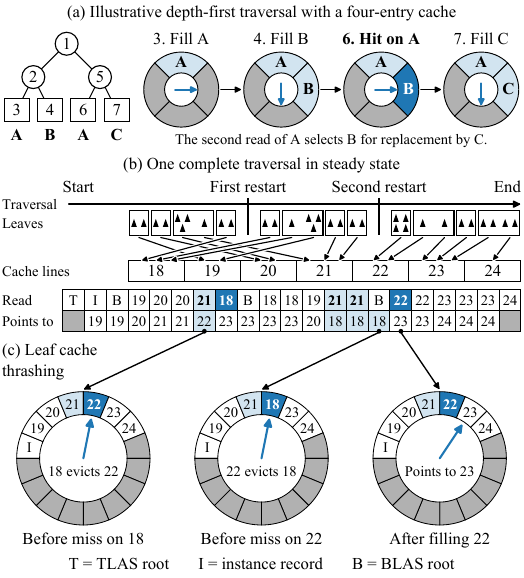}
\caption{(a) Letters denote cache lines. (b) The bottom row gives the line selected for replacement after each read. Dark blue marks misses. (c) The rings show the same entry in dark blue. Gray entries hold no valid line.}
\label{fig:machine}
\end{figure}

\subsection{L0 Replacement Policy}\label{sec:ncmachine}

The leaf cache has room for all the leaf lines in Fig.~\ref{fig:probe}. We therefore examined whether the replacement policy could explain the recurring misses in Fig.~\ref{fig:reuse}a.

We predicted L1 traffic under \ac{LRU}, \ac{FIFO}, tree pseudo-LRU, \ac{SLRU}, \ac{SRRIP}~\cite{jaleelRRIP2010}, and random replacement. Each policy fit only a subset of the measurements.

We selected two rays for which our traversal model predicts reads of the same nodes. Only the second traversal rereads the \ac{BLAS} root. On the GPU, we observed recurring misses only for the second ray.

This difference suggested that a hit could change which line the cache evicts next. Backtracking can require recently accessed nodes, so retaining the last node read may help. The node cache is also likely on the critical path because the \ac{RT} unit must read a node before choosing a child.

We therefore considered \ac{NMRU}, which protects the most recently accessed line without tracking the ages of all entries. To choose among the remaining lines, our model arranges the entries of each cache in a ring with its own pointer (Fig.~\ref{fig:machine}a). After a hit or fill, the pointer marks the entry immediately clockwise from the one accessed.

A leaf can span two cache lines, as in Fig.~\ref{fig:probe}b. Suppose the first read misses and the second hits. If the cache reserves an entry immediately, the hit comes too late to affect that choice. If the cache waits for the data to arrive, the hit can move the pointer and change which line the cache evicts.

The two rules predicted different L1 traffic in \ncmLeafTestCells{} cases. Waiting for the data reproduced \ncmLeafTestExact{} measurements for one set of buffer placements and \ncmLeafTestExactPzero{} for the other. Our model therefore reserves a leaf entry when the data arrive. A node miss reserves an entry immediately.

\subsection{Thrashing in the Leaf Cache}\label{sec:leafthrash}

In steady state, each repetition in Fig.~\ref{fig:reuse}a required two cache line fetches from the L1, although the \ncmExLeafLines{} leaf lines fit in the \ncmRing{}-entry cache. To explain these misses, we reconstructed the sequence of leaf cache accesses using our traversal and replacement models.

If the L0 reset completely between launches, the \ncLaunchLost{} launch would require the same \ncWarmLostSectors{} L1 sector lookups as the first two.

With \ncmExLeafLines{} leaf lines per launch, misses began to recur after \ncmRing{} fills, exactly the capacity of the leaf cache. This suggests that the L0 fills unused entries first. When a launch ends, its lines become invalid but their entries still count as used. Once all entries have been used, the pointer selects the victim.

Fig.~\ref{fig:machine}b shows one traversal. With a \ncmStack{}-entry stack, the \ac{RT} unit processes the \ncmExSlots{} leaves in three groups of \ncmStack{} and rereads the \ac{BLAS} root between groups. The second and third leaves use different triangles in line 20, which accounts for the two consecutive reads.

The bottom row of Fig.~\ref{fig:machine}b shows why lines \ncmExLostA{} and \ncmExLostB{} repeatedly evict each other. In the first group, a hit on line \ncmExPivot{} moves the pointer to the entry holding \ncmExLostB{}. The next read misses, so \ncmExLostA{} replaces \ncmExLostB{} (Fig.~\ref{fig:machine}c). Hits on \ncmExPivot{} in the second group return the pointer to that same entry. Rereading the root affects only the node cache, so the first read of \ncmExLostB{} in the third group evicts \ncmExLostA{}.

This leaves \ncmExLostB{} in place of \ncmExLostA{} at the start of the next traversal. At four sector lookups per miss, this thrashing accounts for the \tNcCardA{} additional L1 lookups per repetition in Fig.~\ref{fig:reuse}a.

Increasing the mesh from 32 to 40 triangles changed the read order. In our model, each line then occupies a separate entry. Although the footprint grew to \ncHeldAgainB{} lines, only the first traversal per launch required L1 lookups.

Across all single-ray microbenchmarks, including those used to fit the model, we predicted the exact number of L1 sector lookups in \ncmRecordsExact{} of \ncmRecords{} measurements. Most discrepancies arose after all leaf entries had been used, when the order of fills can change which lines remain in the cache.

\subsection{Sharing Between SMs}\label{sec:sharing}

We next asked whether one \ac{RT} unit can reuse lines fetched by another. We traced the same rays on two \acp{SM}, separately and concurrently, at two \ac{BVH} base addresses.

\begin{figure}[!htb]
\centering
\includegraphics[width=\columnwidth]{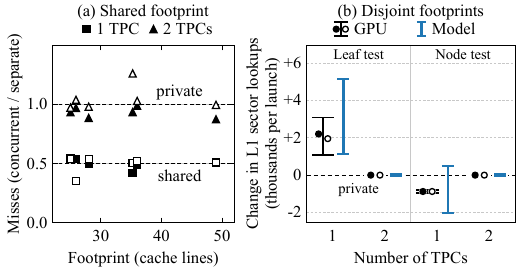}
\caption{In both panels, filled and open markers denote the two \ac{BVH} base addresses. (a) Two \acp{SM} in one \ac{TPC} (squares) or two (triangles). (b) GPU (left) and model (right) ranges. Circles mark the GPU median for each address.}
\label{fig:sharing}
\end{figure}

We divided recurring L0 misses in the concurrent run by the sum from separate runs (Fig.~\ref{fig:sharing}a). With private L0s, each \ac{SM} fetches its own copy of a line, so we expect a ratio near 1. If each fetch serves both \acp{SM}, we expect 0.5.

The ratio ranged from \shareTpcLo{} to \shareTpcHi{} within a \ac{TPC} and from \shareCrossLo{} to \shareCrossHi{} across \acp{TPC}. Since even L1 hits count as lookups, the reduction within a \ac{TPC} suggests reuse ahead of the L1.

These counts combine node and leaf misses. We tested each cache with disjoint footprints so the \acp{SM} could compete for space without reusing each other's lines.

With private L0s, concurrent L1 traffic should equal the sum from separate runs. Across \acp{TPC}, we observed no change. Within a \ac{TPC}, traffic rose for a pair of rays with many leaf lines and fell for a pair with many node lines (Fig.~\ref{fig:sharing}b).

If the \acp{SM} share a replacement pointer, a hit on one can break a cycle of evictions on the other. Sharing only the leaf cache could not explain the drop in the node test. With both caches shared, the predicted ranges included all GPU medians. They also allowed a rise in the node test and missed the smallest increase in the leaf test.

\observation{\label{obs:sharing}The two \acp{SM} in a \ac{TPC} share an L0 with separate caches for internal \ac{BVH} nodes and leaf data. We model each as a fully associative ring of \ncmRing{} entries with its own replacement pointer. Each hit or fill moves the pointer to the entry following the one accessed.}

%% file: tex/5_l1_cache.tex
\section{L1, L2, and DRAM}\label{sec:downstream}

The two \acp{SM} in a \ac{TPC} share the L0, but each has its own L1. Taranco and Gonz{\'a}lez~\cite{taranco2026raytracinggpusimulatorcalibrated} reported that a line's address determines which L1 serves an L0 miss. We identified the relevant address bits and used them to check which lines repeatedly miss in the L0. We also studied contention between traversal reads and shader loads.

\subsection{L1 Address Mapping}\label{sec:home}

We call the \ac{SM} tracing the rays the \emph{issuer} and the other \ac{SM} in its \ac{TPC} the \emph{partner}. If the partner's L1 holds traversal lines, shader loads on the partner can evict them. The issuer should then incur more L1 misses when it retraces the rays.

In each pass, the issuer traced rays through copies of a scene. Their combined footprint fit in the two L1s but exceeded the L0 capacity, so later passes still reached L1. We filled one L1 at a time with shader data and counted L1 misses (lookups minus hits) on the next pass. Dividing the extra misses by the footprint in sectors gave the fraction of lines displaced.

Filling either L1 displaced about half of the traversal lines, whereas filling an L1 outside the issuer's \ac{TPC} caused no extra misses. When we repeated the test on two other \acp{TPC}, the two fractions summed to between \homeRepSumLo{} and \homeRepSumHi{}.

A single \ac{RT} unit thus used both L1s. We varied the \ac{BVH} base address to determine which lines each served. The GPU reports the sum and maximum of L1 lookups across \acp{SM}. With two active L1s, the difference gives the smaller count.

We used the first launch on a fresh device so that every line contributed to the measurement. For each candidate set of address bits, we counted how many were set in each line's address. We assigned lines with even parity to the L1 of \ac{SM}~A in Fig.~\ref{fig:path} and those with odd parity to the L1 of \ac{SM}~B. We call the selected cache the line's \emph{home L1}~\stepHome{}.

Parity of virtual address bits \homeBits{} predicted the split for all \homeCases{} combinations of scene and address. Holding out each of the \homeScenes{} scenes in turn gave the same bits and correctly predicted the omitted counts. All matching subsets agreed through bit \homeBitTop{}. Higher bits varied together, so we could not isolate their contributions. For bit \homeBitTop{} the measurements fit both virtual and physical addressing.

\begin{figure}[t]
\centering
\includegraphics[width=\columnwidth]{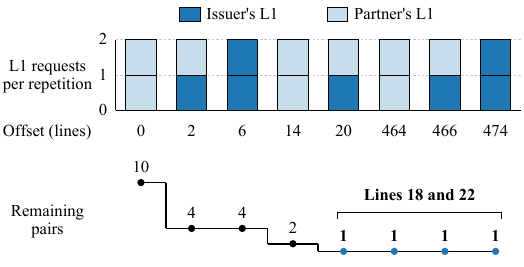}
\caption{Both requests originate from the same \acs{RT} unit. Dark and light blue indicate requests to the issuer's and partner's L1, respectively. The lower plot shows how many pairs of cache lines could still explain the measurements after each change in the \acs{BVH} base address.}
\label{fig:refetch}
\end{figure}

The L1 counts in Fig.~\ref{fig:reuse}a indicate two L0 misses per repetition but do not identify the lines. The reconstruction in Fig.~\ref{fig:machine} suggests that lines~\ncmExLostA{} and~\ncmExLostB{} repeatedly evict each other.

Shifting the \ac{BVH} base address can change each line's home L1 without changing the traversal order. We measured the split in steady state (Section~\ref{sec:counting}). The issuer always had the larger count before we subtracted shader traffic.

To trace the ray in Fig.~\ref{fig:probe}, the \ac{RT} unit reads ten cache lines. For each possible pair of misses, including two on the same line, we computed which L1 would serve each request.

At offset zero, both requests went to the partner's L1 (Fig.~\ref{fig:refetch}). We found ten pairs for which both lines mapped to that L1. After a two-line shift, each L1 served one request. In four of the ten pairs, the lines now mapped to different L1s. Only lines~\ncmExLostA{} and~\ncmExLostB{} accounted for all eight splits.

\observation{\label{obs:home}When a traversal read misses in the shared L0, the address of the requested cache line determines which of the two L1 caches in the \ac{TPC} serves it.}

\subsection{Traversal Lines and Shader Loads}\label{sec:l1}

Traversal and shader lines compete for space in the L1. As in GemAtlas~\cite{wang2026uncoveringmemoryhierarchymodern}, we found \lOneSets{} sets of \lOneWays{} ways with \ac{SLRU} replacement. A new line enters unprotected. A hit protects it, and a fill replaces the least recently used unprotected line.

Tracing the same ray twice need not produce an L1 hit. In a small scene, the L0 may serve the second read, leaving the line unprotected in the L1. We therefore varied the scene size and tested whether shader loads could evict the traversal line.

To select competing shader lines, we varied individual address bits and derived the XOR set index for bits \lOneIdxBitLo{} through \lOneIdxBitHi{}. Higher bits remain uncertain. Traversal displaced shader lines in the predicted sets.

\begin{figure}[t]
\centering
\includegraphics[width=\columnwidth]{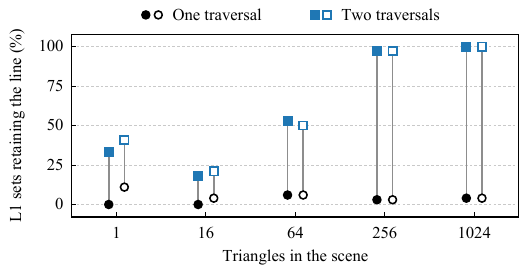}
\caption{Percentage of tested L1 sets retaining a traversal line after four competing shader loads. Each segment compares one and two traversals. Filled and open markers denote the two \acs{BVH} base addresses.}
\label{fig:nodelines}
\end{figure}

We traced a ray once or twice, then loaded four new shader lines into each target set. If all four hit on reuse, they had displaced the traversal line. A protected traversal line left only three ways, so the first shader load missed on reuse. We timed a chain of dependent loads~\cite{wongDemystifying2010,meiDissecting2017,jiaDissectingVolta2018,wang2026uncoveringmemoryhierarchymodern}. Hits took about \lOneHitCycles{} cycles and misses about \lOneMissCycles{}.

After one traversal, at most 11\% of the tested sets retained the line (Fig.~\ref{fig:nodelines}). In the two largest scenes, this fraction rose to 97--100\% after two traversals, as expected if the second read hit in the L1 under \ac{SLRU}. With \ac{LRU}, the four loads would have evicted the line in either case.

We then traced the ray twice and protected two shader lines in the same set. Subsequent loads evicted the traversal line but retained both shader lines. Thus, traversal and shader lines share the limit of \lOneProtMax{} protected ways per set.

Taranco and Gonz{\'a}lez~\cite{taranco2026raytracinggpusimulatorcalibrated} reported a usable L1 capacity of \lOneRgKB{}~KB per \ac{SM} during ray tracing. To test whether set conflicts could explain this limit, we timed a second pass over consecutive cache lines. With no shared memory declared, a compute kernel retained \lOneNoneHeld{} lines and a ray-generation shader retained \lOneRgHeld{}. The same limit held in the path tracer. The shader first missed at \lOneRgLost{} lines, although at most three test lines mapped to any four-way set.

Since misses began before any set filled, we model the \lOneSets{} sets as sharing \lOneRgHeld{} data slots, or line frames. When the pool fills, one set can give up a frame to another~\cite{wang2026uncoveringmemoryhierarchymodern}. A pointer advances by \texttt{\victimStep{}} set indices to select the next victim set. Hit rates on longer chains fit this stride but do not determine it uniquely.

%% file: tex/6_l2_dram.tex
\subsection{Whole-Line Fills and Write-Back}\label{sec:l2}

When a traversal read misses in its home L1, the L1 requests the data from the L2 (Fig.~\ref{fig:path}, \stepLtwo{}). Each additional line in the footprint added one L2 request and four sectors, whether the ray hit or missed the geometry. This confirms the whole-line fills reported by Taranco and Gonz{\'a}lez~\cite{taranco2026raytracinggpusimulatorcalibrated}.

Shader writes also reach the L2 (dashed arrows in Fig.~\ref{fig:path}). In the \ncWarmLost{}-line microbenchmark, the L1 counted the \wtLocalSectors{} local-memory sectors written per trace call as hits. A similar count at the L2 suggests write-through~\cite{zhangInvalidateCompare2024}.

We measured write-back to DRAM~\stepDram{} in a separate microbenchmark that wrote increasingly large regions of global memory. Write-back began at \dirtyKneeMB{}~MB of modified data, half the \ltwoMB{}~MB L2 capacity. At 3~MB, the L2 had written back \fAtThreePct{}\% of the sectors. Clean lines stayed cached up to \cleanEdgeMB{}~MB. This difference is consistent with a limit on dirty ways per set~\cite{zhangInvalidateCompare2024}. The threshold for local shader writes remains unknown.

%% file: tex/7_sensitivity.tex
\section{Simulation and Evaluation}\label{sec:sensitivity}

Repeated traversals show how L0 reuse affects L1 traffic. Shader loads provide a separate test of L1 capacity. In full scenes, rays can share data and traversal reads compete with shader loads for L1 space. We tested the simulator on the microbenchmarks before comparing simulated and measured L1 and L2 traffic per ray in full scenes.

\subsection{Simulation Setup}\label{sec:method-sim}

All measurements in this section come from the RTX 3070 Ti Laptop GPU. The three configurations in Table~\ref{tab:defaults} use a version of Vulkan-Sim~\cite{saedVulkanSim2022} with shader and \ac{RT} pipeline parameters calibrated for this GPU~\cite{taranco2026raytracinggpusimulatorcalibrated}. We held the shaders, \acp{BVH}, and short traversal stack fixed.

The \emph{Vulkan-Sim} baseline uses the simulator's RTX 2060 memory configuration~\cite{vulkansimRTX2060cfg}. It reads triangle records serially, sends each \ac{RT} read directly to the issuer's L1, and fetches individual sectors from the L2.

The other two configurations fetch a leaf's triangle records together, as in prior work~\cite{taranco2026raytracinggpusimulatorcalibrated}. Both use the shared node and leaf caches of Section~\ref{sec:l0}. They differ in L1 capacity, indexing, and replacement.

\emph{Our L0 + Accel-Sim L1} takes these parameters from Accel-Sim's RTX 3070 configuration~\cite{khairyAccelSim2020,accelsimRTX3070cfg}. \emph{Our model} uses the L1 described in Section~\ref{sec:downstream}.

The address mapping in Section~\ref{sec:home} predicted the split of L0 misses between the two L1s in all \homeCases{} placement tests. The simulations used an earlier mapping (bits \sceneHomeBits{}) that disagreed with the GPU in \sceneHomeMissed{} tests. The simulator approximates how requests from different warps interleave and omits early L2 write-back.

\begin{table}[t]
\caption{Microbenchmark results on the GPU and in simulation}
\label{tab:defaults}
\centering\footnotesize\setlength{\tabcolsep}{4pt}
\begin{tabular*}{\columnwidth}{@{\extracolsep{\fill}}lrrrr@{}}
\toprule
\textbf{Footprint} & \textbf{GPU} & \textbf{Vulkan-Sim} & \textbf{Our L0 + Accel-Sim L1} & \textbf{Our model} \\
\midrule
\multicolumn{5}{@{}l}{\textit{Repeated traversal, L1 sector lookups per repetition in steady state}} \\
\quad \ncWarmLost{} lines & \tNcCardA & \tNcVsA & \tNcBaseA & \tNcBaseA \\
\quad \tNcLadderOffLines{} lines & \tNcLadderOffCard & \tNcLadderOffVs & \tNcLadderOffAs & \tNcLadderOffBase \\
\quad \ncHeldAgainB{} lines & \tNcCardB & \tNcVsB & \ncBaseHeldLoop & \ncBaseHeldLoop \\
\addlinespace
\multicolumn{5}{@{}l}{\textit{Sequential shader loads, L1 misses on the second pass}} \\
\quad \lOneRgHeld{} lines & \tFillCardA & \tFillVsA & \tFillAsA & \tFillBaseA \\
\quad \lOneRgLost{} lines & \tFillCardB & \tFillVsB & \tFillAsB & \tFillBaseB \\
\addlinespace
\multicolumn{5}{@{}l}{\textit{Pointer chain, L1 hit fraction with one load per line}} \\
\quad 98~KB & \tChaseCard & \tChaseVs & \tChaseAs & \tChaseBase \\
\bottomrule
\end{tabular*}
\end{table}

\subsection{Microbenchmark Validation}\label{sec:sim-micro}

For these microbenchmarks, the simulator used the \acp{BVH} built by the GPU driver. Table~\ref{tab:defaults} shows the example of Fig.~\ref{fig:probe} and two larger footprints. On the GPU, increasing the footprint from \ncWarmLost{} to \ncHeldAgainB{} lines eliminated the recurring L1 lookups. Both configurations with our L0 reproduced this decrease. The Vulkan-Sim baseline predicted an increase.

The \ncWarmLost{}-line traversal required \tNcBaseA{} L1 sector lookups per repetition on the GPU and in our model. Disabling the L0 raised the simulated count to \dsNoNcAt{}. Triangle records in the same leaf could still share a sector read. Reading the records serially required a separate lookup for each record that used the sector, bringing the count to \tNcVsA{}.

The \tNcLadderOffLines{}-line case was the only one of \tNcLadderCells{} footprints for which our model mispredicted the L0 miss count. All three configurations predicted recurring L1 lookups. The GPU recorded none in the run shown in Table~\ref{tab:defaults}. When we repeated the test, the count varied across launches in \ncmVariableGroups{} of \ncmAllGroups{} groups with the same offset and placement class. In simulation, leaf data always returns in the same order, so the result is deterministic.

The L1 sector count also depends on the amount of data fetched per miss. Our model matched the count for \tNcLadderExact{} footprints and underestimated it by \tNcLadderShortBy{} sectors for \tNcLadderShort{} others. It fetches \tNcInstanceSectors{} sectors for a \tNcInstanceBytes{}-byte instance record, while the measurements suggest a whole line.

The shader tests distinguish the two configurations with our L0. With \lOneRgHeld{} consecutive lines, the GPU and our model had no misses on the second pass. At \lOneRgLost{} lines, the GPU recorded one miss. Our model predicted five, and \emph{\mbox{Our L0 + Accel-Sim L1}} predicted none. For the 98~KB pointer chain, our model predicted a hit fraction of \tChaseBase{}, close to the measured \tChaseCard{}.

\begin{figure*}[!t]
\centering
\includegraphics[width=\textwidth]{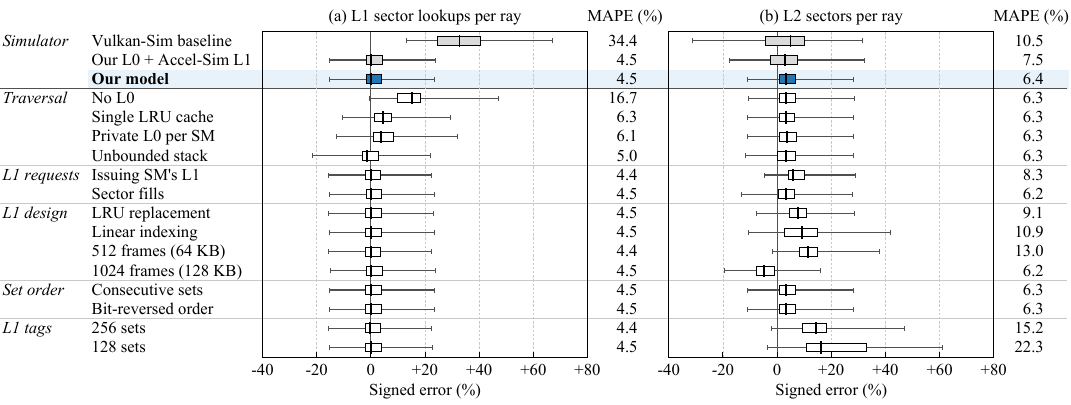}
\caption{Prediction errors on \scenesPaired{} scenes. The first three rows follow Table~\ref{tab:defaults}. The rest show separate variants of \emph{Our model}. The last two vary tag count at fixed capacity. Positive errors indicate overestimation.}
\label{fig:ablate}
\end{figure*}

\subsection{Full-Scene Evaluation}\label{sec:scenes}

We rendered scenes from LumiBench~\cite{liuLumiBench2023}, ORCA~\cite{orcaBistro2017,orcaSunTemple2017,orcaEmeraldSquare2017,orcaZeroDay2019}, TauBench~\cite{alankoTauBench2022}, Khronos glTF~\cite{khronosSampleModels}, and Godot~\cite{godotEngine}. The path tracer used primary, bounce, and shadow rays at $256\times256$ pixels. For full scenes, the simulator rebuilt the \acp{BVH} in the driver's node format, so the trees can differ from those on the GPU. We retained the shader calibration from prior work on scenes in this collection~\cite{taranco2026raytracinggpusimulatorcalibrated}.

Figure~\ref{fig:ablate} compares simulated L1 and L2 traffic with GPU measurements for the \scenesPaired{} scenes that yielded stable readings. It shows the distribution of signed percentage errors and the \ac{MAPE} across scenes. The counts include both shader and traversal traffic.

The Vulkan-Sim baseline overestimated L1 traffic in every scene. Its L1 \acs{MAPE} was \relVsLookAbs{}\%, compared with \abNoLzLookWith{}\% for both configurations with our L0. This comparison also includes the effect of reading triangle records serially in the baseline.

Disabling only the L0 raised the simulated L1 sector count in the \ncWarmLost{}-line test from \tNcBaseA{} to \dsNoNcAt{} per repetition (Section~\ref{sec:sim-micro}). The GPU recorded \tNcCardA{}. Across \scenesPaired{} scenes, L1 \acs{MAPE} rose from \abNoLzLookWith{}\% to \abNoLzLookWithout{}\%, while L2 \acs{MAPE} fell slightly, from \abCapSectWith{}\% to 6.3\%. Thus, a comparison of L2 traffic alone would miss the discrepancy at the L1.

\subsection{Reuse Across Groups of Rays}\label{sec:lzscenes}

Traversal accounted for a median of \rtsShareMed{}\% of all L1 lookups on the GPU. To study this traffic separately, we isolated \ac{RT} sector lookups as in Section~\ref{sec:platform} and averaged three runs per scene. These measurements covered \rtsScenes{} scenes, excluding Bistro Exterior and Emerald Square. With tracing disabled, no residual lookups remained.

\begin{figure}[!b]
\centering
\includegraphics[width=\columnwidth]{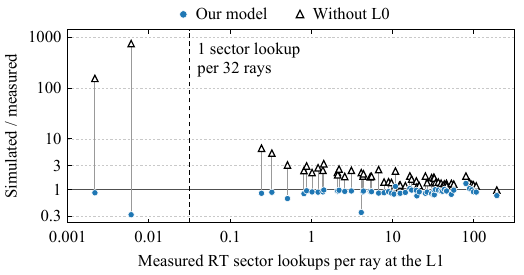}
\caption{Traversal traffic at the L1. Each segment joins predictions for the same scene. The horizontal line marks agreement with the GPU. The dashed line marks one L1 sector lookup per 32 rays.}
\label{fig:rtscenes}
\end{figure}

Rays that hit different triangles still start at the same root. A warp can issue up to 32 rays together. Even if all 32 share one root fetch, each group must issue at least one L1 sector lookup unless it can reuse data or share an outstanding request with another group.

In \rtsBoundN{} scenes, the GPU recorded fewer lookups than this bound (Fig.~\ref{fig:rtscenes}). In one of them, \rtsMinRays{} rays would require at least \rtsMinWarps{} lookups if sharing were confined to each group. The GPU recorded only \rtsMinSectors{} in each run. Sharing within a warp alone cannot account for this result.

These two scenes had the largest overestimates without the L0. Across all \rtsScenes{} scenes, disabling the L0 raised the median ratio of simulated to measured traffic from \rtsBaseMed{} to \rtsNoMed{}. In \rtsNoFarther{} scenes the ratio moved farther from one on the logarithmic scale of Fig.~\ref{fig:rtscenes}.

\subsection{Stack Capacity and L0 Organization}\label{sec:stackimpact}

\begin{table}[t]
\caption{Median changes in traffic per ray relative to our model across all simulated scenes}\label{tab:traffic}
\centering\footnotesize\setlength{\tabcolsep}{2pt}
\begin{tabular*}{\columnwidth}{@{\extracolsep{\fill}}lrrrr@{}}
\toprule
& \multicolumn{2}{c}{\textit{Traversal only}} & \multicolumn{2}{c}{\textit{Including shaders}} \\
\cmidrule(lr){2-3}\cmidrule(l){4-5}
\textbf{Model change} & \textbf{Sectors read} & \textbf{L1 lookups} & \textbf{L1 lookups} & \textbf{L2 sectors} \\
\midrule
Unbounded stack & \abStackMed{}\% & \abStackRtLookups{}\% & \abStackAllLookups{}\% & \abStackAllSectors{}\% \\
No L0 & \abNoLzReads{}\% & \abNoLzRtLookups{}\% & \abNoLzAllLookups{}\% & \abNoLzAllSectors{}\% \\
\bottomrule
\end{tabular*}
\end{table}

An unbounded stack avoided some node reads during backtracking. Traversal sector reads fell by \abStackMedMag{}\% at the median (Table~\ref{tab:traffic}). The reduction was smaller at the L1 because the L0 had already served some of these reads. Including shader traffic further reduced it.

Removing the stack limit changed L1 \acs{MAPE} from \abNoLzLookWith{}\% to \abStackLookWithout{}\%. A paired Wilcoxon signed-rank test on absolute errors found no significant difference ($p > 0.05$). The microbenchmarks in Section~\ref{sec:modeltests} distinguish stack capacities more clearly.

Disabling the L0 barely changed the number of traversal reads. Many reads that hit in the L0 or merged with pending requests now reached the L1 separately. At the median, traversal lookups at the L1 rose by 62.0\%. Including shaders, L1 lookups rose by 13.0\% and L2 sectors by only 0.1\%.

L1 error also depended on the organization of the L0 (Fig.~\ref{fig:ablate}a). Dividing each cache equally between the two \acp{SM} preserved capacity but prevented sharing. A single \abLruSectors{}-sector \ac{LRU} cache changed capacity, partitioning, and replacement together. Both alternatives increased absolute L1 error, as did removing the L0 (paired tests, $p < 0.01$ each). Enabling the L0 reduced absolute L1 error by more than 0.10 percentage points in \abNoLzLookFar{} of \scenesPaired{} scenes.

\subsection{Traffic Beyond the L0}\label{sec:impact}

L2 \acs{MAPE} was 10.5\% for the Vulkan-Sim baseline, \relAsSectAbs{}\% for \emph{Our L0 + Accel-Sim L1}, and \abCapSectWith{}\% for our model (Fig.~\ref{fig:ablate}b).

Routing all L0 misses to the issuer's L1 increased traversal misses at the L1 by \abOwnMedMag{}\% at the median. Absolute L2 error rose by more than 0.10 percentage points in \abOwnSectFar{} of \scenesPaired{} scenes.

L2 sector counts alone cannot establish the L1 fill size or capacity. In separate experiments, we replaced whole-line fills with sector fills and increased L1 capacity from \lOneRgKB{} to 128~KB. Each change reduced L2 \acs{MAPE} from \abCapSectWith{}\% to 6.2\%, a difference of 0.2 percentage points. L1 \acs{MAPE} remained at \abNoLzLookWith{}\% to the precision shown in Fig.~\ref{fig:ablate}a.

On the GPU, each additional line in the footprint generated one L2 request for four sectors (Section~\ref{sec:l2}). Fetching sectors individually increased simulated traversal requests to the L2 by \abSecMedMag{}\% at the median.

The measured L1 capacity available to the path tracer was \lOneRgKB{}~KB per \ac{SM} (Section~\ref{sec:l1}). At 128~KB the simulator underestimated L2 traffic on average. The mean signed error changed from \abCapSectErrWith{}\% to \abCapSectErrWithout{}\%.

The last two rows of Fig.~\ref{fig:ablate} isolate the effect of extra L1 tags. With linear indexing and \abFrames{} data frames, doubling the number of sets from \abHalfSets{} to \abTagSets{} reduced L2 \acs{MAPE} from \abFtagSectWithout{}\% to \abFtagSectWith{}\%.

Our full-scene comparison ends at the L2. In the \simZeroHiMB{}~MB write microbenchmark of Section~\ref{sec:l2}, all three configurations kept every dirty line in the L2. The GPU had already written \fAtThreePct{}\% of the sectors back to DRAM.

\observation{\label{obs:ablate}Across \scenesPaired{} scenes, modeling the L0 reduced the mean absolute percentage error in L1 lookups per ray from \abNoLzLookWithout{}\% to \abNoLzLookWith{}\%. The corresponding errors in L2 sectors per ray were 6.3\% and \abCapSectWith{}\%.}

%% file: tex/8_related_work.tex
\section{Related Work}\label{sec:related}

GPU microbenchmarks use controlled sequences of loads to determine cache capacity, indexing, and replacement policies~\cite{wongDemystifying2010,meiDissecting2017,jiaDissectingVolta2018,jia2019dissectingnvidiaturingt4,wang2026uncoveringmemoryhierarchymodern} and stores to study write policies~\cite{zhangInvalidateCompare2024}. Similar experiments on CPUs distinguish replacement policies by varying the order of accesses~\cite{abelReplacement2013,abelNanoBench2020,vilaCacheQuery2020}. During \ac{BVH} traversal, however, the \ac{RT} unit determines the order of reads. We therefore designed scenes and rays for which competing models of traversal and caching predict different L1 traffic.

Several approaches reduce the storage required for tree traversal. Ylitie et al.~\cite{ylitieEfficient2017} compress the traversal stack. Other algorithms recover discarded branches by revisiting parts of the tree~\cite{horn2007kdtree,laine2010restart}. Jung et al.~\cite{jungHierarchical2025} instead use a second stack in shared memory to hold entries that overflow the first. For wide \acp{BVH}, Vaidyanathan et al.~\cite{vaidyanathanWide2019} use a counter at each level to skip completed subtrees when restarting from the root.

NVIDIA patents describe a short traversal stack and separate caches for nodes and primitives~\cite{laine2019shortstack,muthler2021l0}. During a restart, the starting node determines which nodes the \ac{RT} unit rereads, while the L0 replacement policy affects how many of those reads reach the L1. Our microbenchmarks separate these effects on an Ampere GPU.

Vulkan-Sim~\cite{saedVulkanSim2022} has enabled studies of hardware ray tracing, including treelet prefetching~\cite{chouTreelet2023}. Taranco and Gonz{\'a}lez~\cite{taranco2026raytracinggpusimulatorcalibrated} reported evidence of a shared cache between the \ac{RT} units and the L1 caches. They also found that the address selects the destination L1 and that the L1 fetches whole cache lines. The replacement policy of the shared cache remained unknown, so they modeled it using \ac{LRU}. We characterize the organization and replacement policy of the L0, identify the address bits that select the home L1, and evaluate how these mechanisms affect the accuracy of simulated memory traffic.

%% file: tex/9_conclusion.tex
\section{Conclusion}\label{sec:conclusion}

We used microbenchmarks to characterize the \ac{RT} memory path on an NVIDIA Ampere GPU. Our measurements support a \ncmStack{}-entry traversal stack per ray and a shared L0 with separate \ncmRing{}-entry caches for \ac{BVH} nodes and leaf data.

The interaction between traversal and caching has implications for the design of ray tracing hardware. A larger traversal stack can avoid repeated node reads, but its benefit in terms of memory traffic depends on how effectively the L0 already serves those reads.

Across \scenesPaired{} scenes, incorporating the L0 into an existing GPU simulator reduced the mean absolute percentage error in L1 lookups per ray from \abNoLzLookWithout{}\% to \abNoLzLookWith{}\%. Our findings provide a basis for evaluating traversal algorithms, cache organizations, and memory system optimizations under conditions that more closely reflect commercial ray tracing hardware.